\documentclass[manuscript,modern,amsmath]{aastex702}

\shorttitle{P9 Orbit Disruptions}
\shortauthors{Zeebe}

\graphicspath{{./}{../fig/}}

\newcommand{\rev}{\textcolor{black}}
\newcommand{\Om}{\mbox{$\Omega$}}
\newcommand{\om}{\mbox{$\omega$}}
\newcommand{\vpi}{\mbox{$\varpi$}}
\newcommand{\sig}{\mbox{$\sigma$}}
\newcommand{\Gam}{\mbox{$\Gamma$}}
\newcommand{\tht}{\mbox{$\theta$}}
\newcommand{\del}{\mbox{$\delta$}}
\newcommand{\D}{\mbox{$\Delta$}}
\newcommand{\x}{\mbox{$\times$}}
\newcommand{\e}[1]{\mbox{$\x{10}^{#1}$}}
\renewcommand{\v}[1]{\mbox{$\boldsymbol{#1}$}}
\renewcommand{\deg}{\mbox{$^\circ$}}
\newcommand{\rmx}{\mbox{$r_{\rm max}$}}
\newcommand{\Msun}{\mbox{$M_\odot$}}
\newcommand{\Mearth}{\mbox{$M_\oplus$}}
\newcommand{\bfc}{\mbox{$\overline{f}$}}
\newcommand{\sfc}{\mbox{$f^*$}}
\newcommand{\nCE}{\mbox{$n_{\rm CE}$}}

\newcommand{\tao}{500}
\newcommand{\SI}{Appendix}

\newcommand{\orb}{{\tt orbitN}}
\newcommand{\hnb}{{\tt HNBody}}
\newcommand{\apy}{{\tt astropy}}
\newcommand{\appr}{\hyperref[sec:appr]{Approach}}
\newcommand{\res}{\hyperref[sec:res]{Results}}
\newcommand{\disc}{\hyperref[sec:disc]{Discussion}}
\newcommand{\meth}{\hyperref[sec:meth]{Methods}}

\newcommand{\giturl}{\url{github.com/rezeebe/orbitN}}

\renewcommand\baselinestretch{0.9} %

\begin{document}

\title{Disruptions of Planet Nine's Orbit due to Stellar Encounters}

\author[0000-0003-0806-8387]{Richard E. Zeebe}
\affiliation{
University of Hawaii at Manoa, SOEST,
Honolulu, HI 96822, USA. \\ \\
{{\rm In revision. \\
Initial journal submission in different form 03 Feb 2026.}}
}
\email[show]{zeebe@soest.hawaii.edu}

\begin{abstract}
Based on observational evidence from Kuiper Belt Object
(KBO) dynamics, a massive outer solar system perturber
was proposed over ten years ago,
known as Planet Nine (P9).
Despite a decade of intense research and observational 
programs, P9's discovery still remains elusive. 
Here we show that P9's long-term orbit behaves erratically
owing to gravitational effects from passing \rev{field} stars. 
P9's semimajor
axis, eccentricity, and inclination shift abruptly following 
close stellar encounters and fluctuate widely over its lifetime. 
Importantly, critical KBO dynamical features persist for several 
100 million 
years, even after P9 removal from the solar system.
Thus, large shifts 
in P9's orbit following stellar encounters 
during the recent past are
undetectable, impeding or precluding P9's discovery.
Our results also reconcile contradictory evidence for P9's 
inferred location.
\end{abstract}




\section{Introduction \label{sec:intro}}

\begin{figure}[t]
\centering
\vspace*{-03cm}
\includegraphics[width=1.0\textwidth]{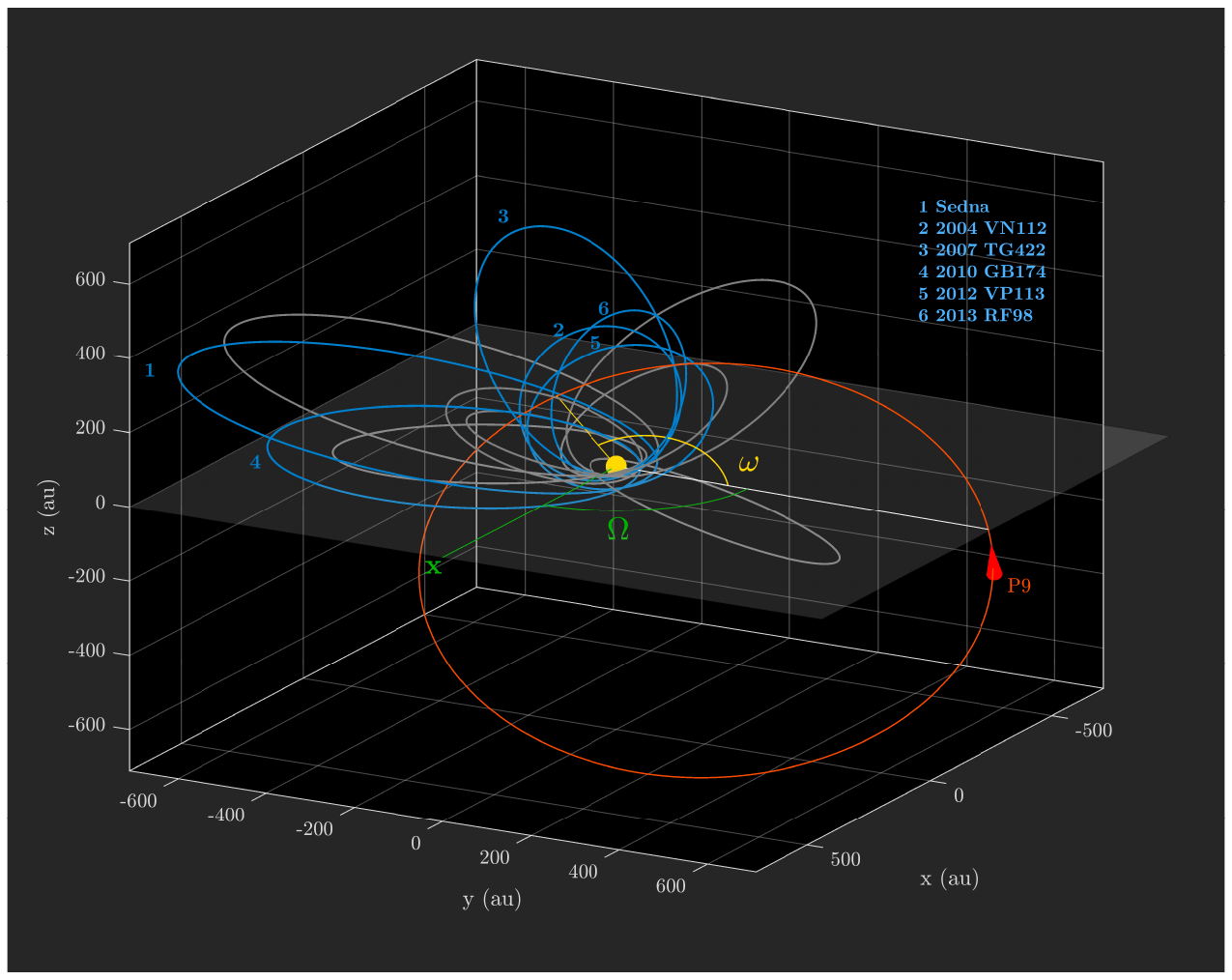}
\vspace*{-02cm}
\caption{
Orbits of selected distant KBOs and P9. Planetary orbits 
(Mercury-Neptune) are not 
shown; the transparent gray plane indicates the ecliptic.
For clarity, examples of only six KBO orbits are highlighted (blue) 
and labeled \citep{fuente16}. Additional orbits shown (gray) were 
included in the selection of \citet{brownbatygin21}.
P9's orbit (red) uses
$a = 701$~au, $e = 0.6$, $I = 33\deg$, $\Om = 89\deg$, and 
$\om = 142\deg$ \citep{fuente16}.
The distant KBOs show clustering in, e.g., the longitude of perihelion
$\vpi = \Om + \om$, where \Om\ and \om\ are the longitude
of the ascending node (green arc) and the argument of perihelion 
(yellow arc), illustrated for P9. Briefly, \vpi\ here describes the orientation 
of the orbit's major axis in space, measured as the angle from a 
fixed point ($x$-axis) to the line of apsides (yellow line),
passing through the line of nodes (white line) that connects 
to the point where the body crosses the ecliptic. Note the 
anti-alignment of the KBOs' vs. P9's orbital axes.
\label{fig:KBOspace}
}
\end{figure}

The orbital configuration of certain distant KBOs exhibit unusual 
features such as clustering in the longitude of perihelion $\vpi$, 
which relates to the orientation of the orbit's major axis in space.
Briefly, the orbits show surprising alignment, not unlike 
a fanned deck of cards (Fig.~\ref{fig:KBOspace}), which
is highly unlikely to be coincidental but demands 
a dynamical explanation. One viable explanation invokes a yet unseen, 
massive outer solar system perturber \citep{trujillo14,fuente14},
dubbed Planet Nine (P9) \citep{batyginbrown16,brownbatygin16}. 
In addition to the distant KBO orbits, P9 explains other 
solar system features, including solar obliquity, orbits of 
certain trans-Neptunian objects, high-inclination dynamics,
and more \citep[e.g.,][and refs. therein]
{baileybatygin16,gomes17,batygin24tno}.
The prospect of a massive, undetected planet in our
solar system has prompted a flurry of theoretical studies and 
observational programs over the past decade 
\citep[e.g.,][and refs. therein]{batygin24tno,phan25,napier21s,holman25}.
Yet, P9's discovery still remains elusive.

The search for P9 has largely focused on specific on-sky 
locations inferred from, for example, P9's likely orbit based
on its effect on KBO orbits. Importantly, P9's orbit
is inferred assuming stable P9 long-term orbital 
parameters. The assumption is usually justified  
based on general cross sections for interactions
between P9 and passing field stars that yield low estimated 
probabilities for ejecting P9 over the Sun's age
($\lesssim 3$\%, \citet{liadams16},
excluding the birth cluster phase, 
\citet{batyginbrown21,nesvorny23,pfalzner24}).
\rev{
Thus, while chances for P9 ejection have been estimated, exploring 
relevant \textit{changes} in P9's orbit due to stellar encounters
appears to be lacking.
}
Moreover, subsequent theoretical studies have largely focused on
P9's effects on the orbits of other solar system bodies, rather 
than P9's orbit itself, hitherto \rev{mostly} presumed stable.
However, using direct $N$-body integrations of the outer
solar system and P9 over 4.4~Gyr, 
we show here that P9's orbit behaves erratically
due to gravitational effects from stellar flybys 
\citep{zeebe26p9}. P9's semimajor
axis, eccentricity, and inclination
shift abruptly following close stellar encounters
and fluctuate widely over its lifetime, impeding or 
precluding P9's discovery in the case of recent orbital shifts.

\section{Approach: Overview \label{sec:appr}}

We performed direct $N$-body ensemble integrations 
over 4.4~Gyr of the outer solar system and P9, including
Jupiter, Saturn, Uranus, Neptune, and Pluto (\meth\
and \SI~\ref{app:Pluto}). 
In a separate set of simulations, we also tested
stellar flyby effects on the Kuiper belt population 
(\SI~\ref{app:kbelt}). 
Inner solar system dynamics \citep{zeebelourens19}
were excluded as justified in previous studies, e.g.,
\citet{fuente16,batyginbrown21,siraj25X}. Random passing 
\rev{field} stars
were included in the simulations as before \citep{zeebehernandez25} 
using our integrator package \orb\ \citep{zeebe23aj} (\meth).
We conducted several tests to confirm that our simulations
properly resolve close stellar encounters (\disc, \meth).
Four sets of ensemble integrations were performed ($N = 120$ 
each), one set with P9's initial semimajor axis $a_9 = 500$ and 
three sets at 700~au \citep{batyginbrown21,fuente16} over the interval
$t$~=~[$-$4.4~0]~Gyr, starting at $t = 0$. 
Each set included 120 different sequences of random flybys,
two sets using stellar parameters from \citet{garcia01}, 
and one each from \citet{heisler87} and \citet{reid02}
(G01, H87, and R02, \meth).
Our integrations start in the present, which provides the most
accurate planetary initial conditions based on observations/ephemerides
and feasible parameters for P9's presumed present orbit.  
The equations of motions are then integrated backward in time,
providing a check on the simulations' compatibility with the 
known solar system history. Importantly, however, stellar 
encounters were generated randomly (except for star
HD~7977, \SI~\ref{app:starhd}), hence individual
encounters just serve as examples for possible effects on 
P9's orbit. While stellar encounters may be inferred
from observations, such studies suffer from incompleteness
and have restrictive effective time limits (e.g., 5-10~Myr for 
\citet{bailer18}), which is insufficient as input to drive 
Gyr-scale simulations.
Because the physical laws involved and integrations 
are fully time-reversible (if properly resolving orbits, 
encounters, etc.), the simulation's time direction is
not critical (random flyby trajectories may also be flipped).
Furthermore, because of randomization, the actual simulation time
of close encounter (CE) events is arbitrary.
Thus, following CEs, P9's past orbit may 
have shifted repeatedly between lower and higher orbits, and vice 
versa, including in the past few 100~Myr (\res).

All simulations were carefully inspected and screened for
CEs that could cause unrealistic disruptions incompatible
with the solar system's history (for
Kuiper belt population, see \SI~\ref{app:kbelt}). 
One of 120 flyby sequences (covering 4.4 Gyr each) included 
a CE within $<$100~au (R107) that led to planetary ejections 
and was discarded from the ensembles (\meth).
Importantly, we found that P9's orbit disruption
not simply depends on the CE impact strength but also on the 
specific stellar trajectory and P9's concurrent position in 
its orbit (true anomaly).
Note that passing stars also affect the main KBO population
(\SI~\ref{app:kbelt}).

\section{Methods \label{sec:meth}}

\subsection{Ensemble Integrations}
For the 4.4~Gyr ensemble simulations, we employed our integrator 
package \orb\ \citep{zeebe23aj} using the symplectic integrator and 
Jacobi coordinates \citep{wisdom91,zeebe15apj},
rather than democratic heliocentric coordinates, which 
underestimate instability \citep{zeebe15apj,rein26dh,hernandez26dh}.
For integration coordinates and Pluto's orbit, see \SI~\ref{app:Pluto}.
Our direct $N$-body integrations encompass
the outer solar system and P9, including
Jupiter, Saturn, Uranus, Neptune, and Pluto. 
For effects on Pluto and the Kuiper belt population, 
see \SI~\ref{app:Pluto} and~\ref{app:kbelt}.
Inner solar system dynamics were excluded 
\citep{fuente16,batyginbrown21,siraj25X}. 
Random passing \rev{field} stars
were included in the simulations as before \citep{zeebehernandez25} 
(see below). Although small for outer solar system orbits, we also
included contributions from general relativity (GR) for completeness, 
available as Post-Newtonian effects due to the dominant mass
\citep{zeebe23aj}.
Initial conditions for 
the positions and velocities of the planets and Pluto 
were generated 
from the DE431 ephemeris \citep{folkner14} using the SPICE 
toolkit. We had previously also tested the latest
JPL ephemeris DE441 \citep{park21de}, which makes little
difference for practical applications \citep{zeebe23aj}.
Initial coordinates were obtained at JD2457400.5 in the 
ecliptic reference frame, corresponding to the P9 and KBO 
coordinates given in \citet{fuente16}.
The integrations used a timestep $\Delta t = -192$~days
($|\Delta t| <$1/20 of Jupiter's orbital period, sufficient to 
adequately resolve its effective perihelion period
\citep{wisdom15,hernandez22}.
We conducted several tests to confirm that our simulations
properly resolve CEs with passing stars (below).

\subsection{Accuracy Tests}
Several tests were performed to ensure that our 2nd-order symplectic
integrator with fixed timestep properly resolves CEs
with passing stars. \orb\ uses the Wisdom--Holman method (WH)
\citep{wisdom91}. Based on analysis of terms in the Hamiltonian 
splitting, we have demonstrated previously that the
WH method's assumptions hold even for close hyperbolic flybys of 
solar-mass stars
\citep{zeebehernandez25}. In addition, we conducted several numerical
test here by rerunning and zooming in on several CEs of the present 
ensemble integrations using different algorithms.
For example, run \#48 (G01) with initial $a_9 = 700$~au (R048 
hereafter) includes a strong CE at $t_{ce} \simeq -1.04053$~Gyr, 
with $a_9 \simeq 2000$~au for $t < t_{ce}$ (Figs.~\ref{fig:aei9} 
and~\ref{fig:rerun}). 
Note that the physical laws and integrations (if properly resolved) 
are fully time-reversible. Hence, the simulation's time direction 
is not critical. Rerun of the CE with \orb\ and 
$\Delta t = -2$~days (instead of $-192$~days), as well as a 
fundamentally different integration method (Bulirsch-Stoer 
algorithm), yielded essentially indistinguishable results 
(Fig.~\ref{fig:rerun}). We used the Bulirsch-Stoer algorithm 
as implemented in \hnb\ \citep{rauch02} with an accuracy parameter
$\epsilon = 10^{-12}$. The maximum relative difference
in $a_9$ between the three methods across the interval shown in 
Fig.~\ref{fig:rerun} is of order $10^{-5}$ .

\subsection{Stellar Flybys \label{sec:flybys}}
To generate random stellar flyby parameters, we followed 
the method by \citet{heisler87}, using stellar parameters 
from \citet{garcia01}, \citet{heisler87}, and \citet{reid02} 
(hereafter G01, H87, and R02,
see \citet{zeebehernandez25,rickman08} for more details).
G01 tends to yield larger stellar masses ($m$'s) at somewhat 
higher frequency, mostly due to a generally higher number 
density at a given mass \cite[see Fig.~2 in][]{zeebehernandez25}.
Hence we tested both sets of stellar parameters (\res).
Furthermore, G01 and H87 do not include stellar masses 
$m<$0.21 and $m<$0.11~\Msun, respectively. Thus, we also
tested \citet{reid02}'s parameterization for main-sequence stars
and included  $m \geq 0.08$~\Msun\ (\SI~\ref{app:mfunc}).
Note that the reference total mass density used here
(0.036~\Msun~pc$^{-3}$, \citet{heisler87,reid02}) refers to 
main-sequence stars. White dwarfs contribute additional
0.005~\Msun~pc$^{-3}$.

The standard model \citet{heisler87} gives a mean stellar 
encounter rate $\Gam \simeq 13$~Myr$^{-1}$ within $\rmx = 1$~pc.
However, using Gaia observations and
accounting for incompleteness by sampling from 
a self-consistent Galaxy model \citep{bailer18}, gives 
$\Gam \simeq 20$~Myr$^{-1}$ (\SI~\ref{app:exce}).
In our numerical simulations, stars were injected 
after certain time intervals with an average encounter rate
of $\sim$18.5~Myr$^{-1}$ and $\sim$20.6~Myr$^{-1}$
(G01 and H87/R02 parameters), 
more consistent with \citet{bailer18}.

Stars were injected at random positions/velocities
into a sphere with radius \rmx\
after roughly equal time intervals, i.e.,
either after $\sim$50~kyr, or when the previous star's
heliocentric distance
again exceeded 1~pc, whichever occurred last.
Note that $\rmx = 1$~pc was selected in the literature,
for example, to include aphelion distances of most
comets \citep{remymignard85}. We use the same value here
and note that the impact of flybys on the solar system from 
encounters with $d \ \gtrsim \ 1$~pc is relatively small
\citep{zeebehernandez25}.
\rev{For more information on stellar injections/removal and
energy conservation, see \SI~\ref{app:injerg}.}
We generated 120 different sets of random stellar parameters
\rev{
with masses and velocities according to the stellar type for 
each option
}
\citep{garcia01,heisler87,reid02} over 4.4~Gyr, used in the ensemble 
integrations with $a_9 = 500$ 
and 700~au \citep{batyginbrown21,fuente16} (see \appr).
\rev{
Note that stellar mass and velocity dispersion depends
on the stellar type drawn, which, in turn, depends on the stellar
mass function (\SI~\ref{app:mfunc}). Hence for the same random
number and stellar
type drawn, injection coordinates (positions and velocities)
were identical among the three options (otherwise only
positions --- with typically small differences in mass 
and velocity).
}
All other integration parameters were held constant.

One of 120 flyby sequences (covering 4.4 Gyr each) included 
a CE within $<$100~au (R107) that led to planetary ejections 
and was discarded from the ensembles. Across the total 
ensemble interval of $120 \x 4.4$~Gyr, our routine produced
two flybys within $<$100~au, roughly consistent 
with Eq.~(\ref{eqn:gam}), which yields 0.0047~Gyr$^{-1}$,
or $\sim$2.5 for the total ensemble interval ($120 \x 4.4$~Gyr). 
Note that
Eq.~(\ref{eqn:gam}) only provides an estimate, plus limitations
of rare event statistics apply. Notably, the second flyby
$<$100~au only caused small shifts in the planetary orbits,
while $\D a_9 > 200$~au.

\subsection{KBO Integrations}
The dynamical lifetime ($\tau$) of distant KBOs was estimated
based on KBOs orbits integrated for 500~Myr, 
starting from their present observed orbits \citep{fuente16}. 
The integrations
encompassed the outer solar system and included, excluded P9,
and used $a_9 = 701$~au, as well as 1000~au.
For the KBO integrations, we used the Bulirsch-Stoer algorithm 
as implemented in \hnb\ \citep{rauch02} with an accuracy parameter
$\epsilon = 10^{-12}$, which properly resolves CEs,
e.g., between KBOs and P9.

\section{Results \label{sec:res}}

\begin{figure}[t]
\def\wdt{0.77}
\def\hsp{-6.6cm}
\vspace*{-03cm}
\hspace*{-5.9cm} 
\includegraphics[width=\wdt\textwidth]{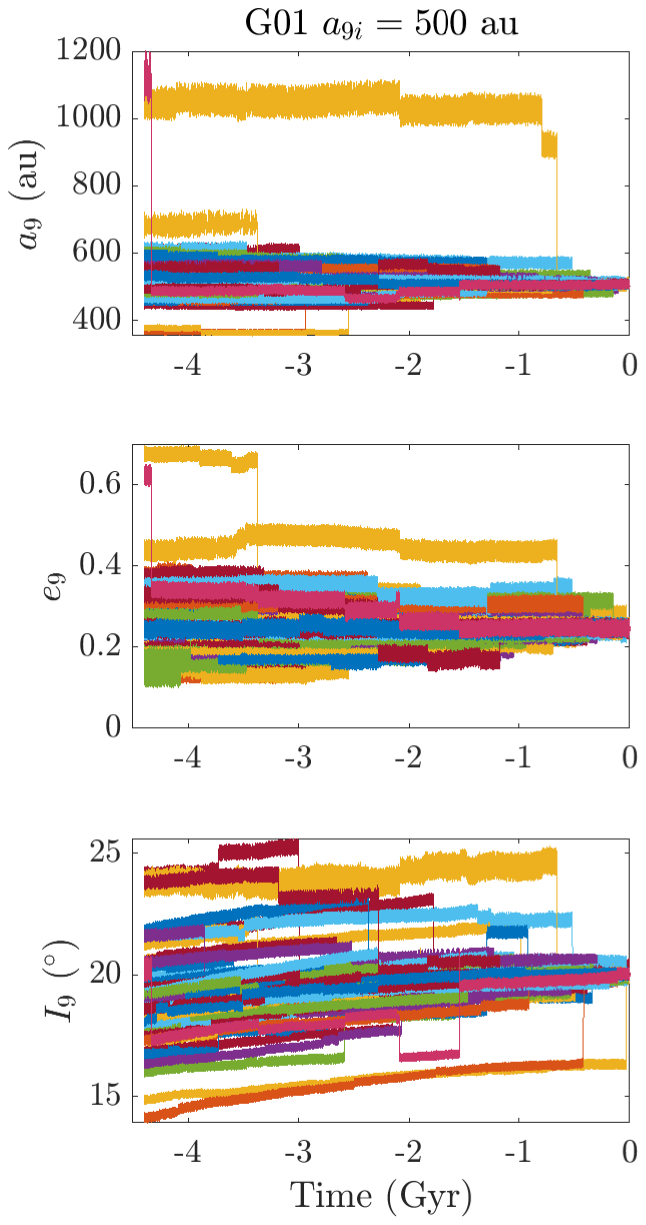}\hspace*{-6.3cm}
\includegraphics[width=\wdt\textwidth]{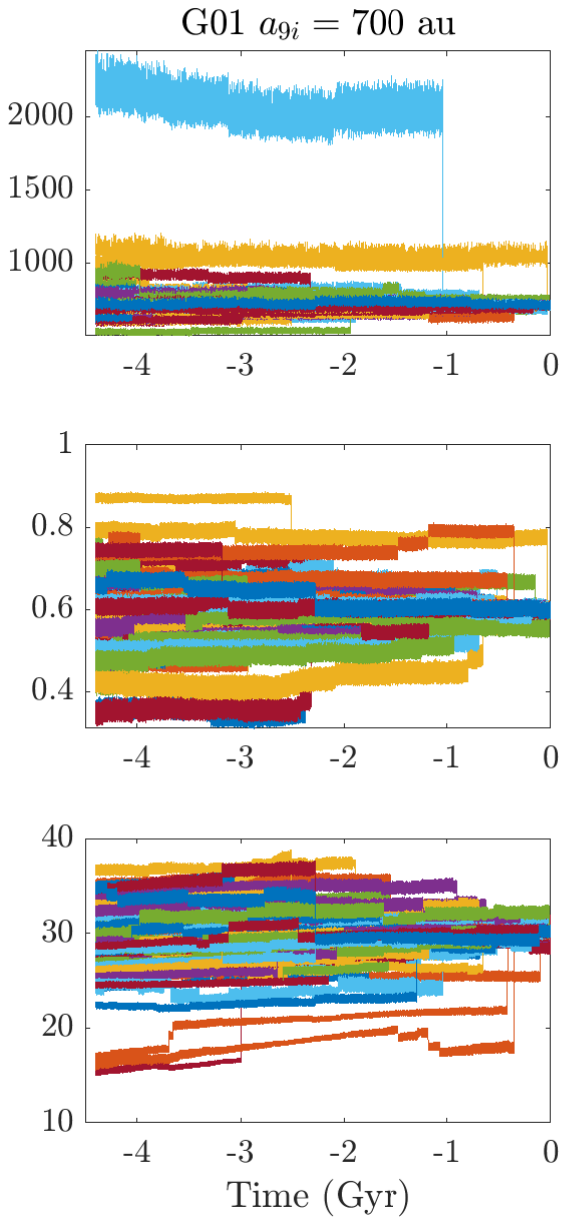}\hspace*{\hsp}
\includegraphics[width=\wdt\textwidth]{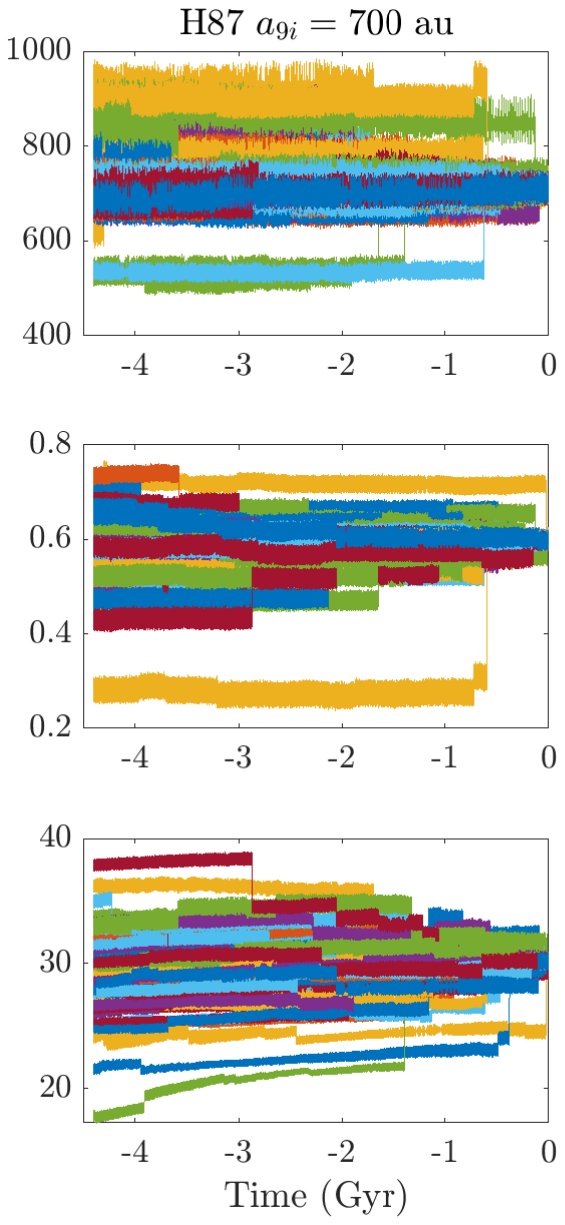}\hspace*{\hsp}
\includegraphics[width=\wdt\textwidth]{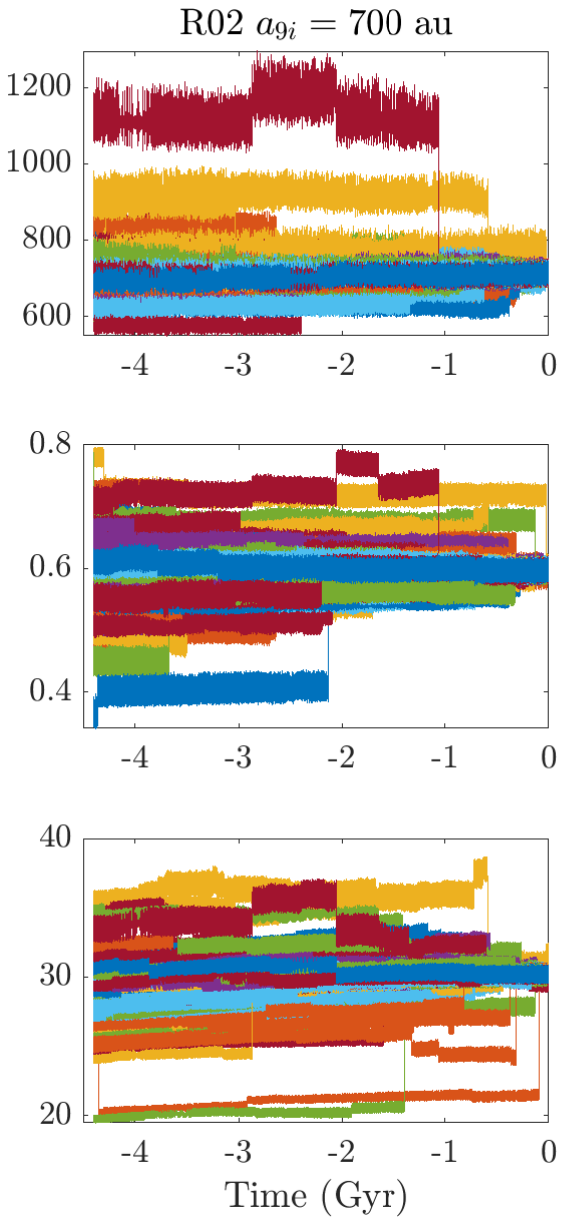}
\vspace*{-01.5cm}
\caption{
Ensemble integration results for the outer solar system and P9 over 
4.4~Gyr including stellar encounters. Orbital parameters 
$a, e$, and $I$ are P9's semimajor axis, eccentricity, and inclination.
Left panels: $m_9 = 5$\Mearth,
initial $a_9 = 500$~au, $e_9 = 0.25$, and $I_9 = 20\deg$
\citep{batyginbrown21} at $t = 0$~Gyr.
Center-left, center-right and right panels: $m_9 = 10$\Mearth,
initial $a_9 = 700$~au, $e_9 = 0.6$, and $I_9 = 30\deg$ 
\citep{fuente16}.
G01, H87, R02: stellar parameters from \citet{garcia01,heisler87,
reid02}.
Abrupt shifts in P9 parameters
are due to close stellar encounters (\meth). 
\rev{
Results from 119 runs (see Section~\ref{sec:flybys}) are plotted
on top of each other in each panel. Some graphs are hence not 
visible, or only partly.
}
\label{fig:aei9}
}
\end{figure}

Our simulations show that P9's orbital parameters vary 
widely over 4.4~Gyr, including
semimajor axis, eccentricity, and 
inclination ($a_9, e_9$, and $I_9$, Fig.~\ref{fig:aei9}). 
Following close stellar encounters, P9's orbital parameters 
shift abruptly to lower or higher values, effectively rendering 
P9's long-term orbit erratic (not to imply dynamically chaotic). 
For example, the minimum and maximum difference
$\Delta a_9 = a_9(t) - a_9(t_0)$ of the simulations 
were $-196$~au and $+1,748$~au.
Importantly, CEs causing significant P9 orbit shifts
were primarily due to close approaches, not large stellar 
masses, say $m \gg \Msun$ (\SI~\ref{app:exce}),
or due to neglecting stellar masses $<$0.1~\Msun\ 
(\SI~\ref{app:mfunc}).
For probability estimates of P9 orbit shifts, which depend
on the metric selected and are uncertain, see 
\SI~\ref{app:est}. Note that while statistics provide clues 
about likelihood, the probabilities here are somewhat arbitrary
and do not reveal whether an event occurred or not.

We did not find P9 ejections in our integrations (\disc).
However, \rev{it is unlikely} that P9 has remained in its 
currently inferred orbit over 4.4~Gyr.
P9's orbit may also have shifted during the past few 100~Myr,  
which is undetectable, however, because distant KBO dynamical 
features induced by P9 persist for several 100~Myr, even after P9 
removal from the solar system \citep{clement20,batygin24tno}.
To explore the dynamical lifetime ($\tau$) of distant KBOs,
we integrated the orbits of several distant KBOs for 500~Myr, starting
from their present observed orbits \citep{fuente16,brownbatygin21}. 
Importantly, the sole purpose of the 500-Myr integration is
to estimate $\tau$ and hence has to focus on KBOs exhibiting 
$\vpi$ clustering (for the general KBO population, 
see \SI~\ref{app:kbelt}). Also, the long-term KBO orbit 
stability depends on P9 parameters \citep[e.g.,][]{fuente16} and 
thus requires KBO orbits compatible with P9's orbit, here 
selected for Orbit A in \citet{fuente16}, $a_9 = 701$~au 
(Fig.~\ref{fig:KBOsP9}).
The integrations encompassed the outer solar system, KBOs, and 
included P9, excluded P9, as well as a test 
\rev{
that included P9 and a stellar CE at the start of the integration, 
which shifted $a_9$ from 701 to $\sim$900~au.}
Note that all simulated KBOs show confinement for Orbit~A and 
$a_9 = 701$~au (below).
We used an algorithm that properly resolves CEs,
e.g., between KBOs and P9 (\meth).

\def\wdt{0.96}
\begin{figure}[t]
\centering
\vspace*{-06cm}
\hspace*{-00cm}
\includegraphics[width=\wdt\textwidth]{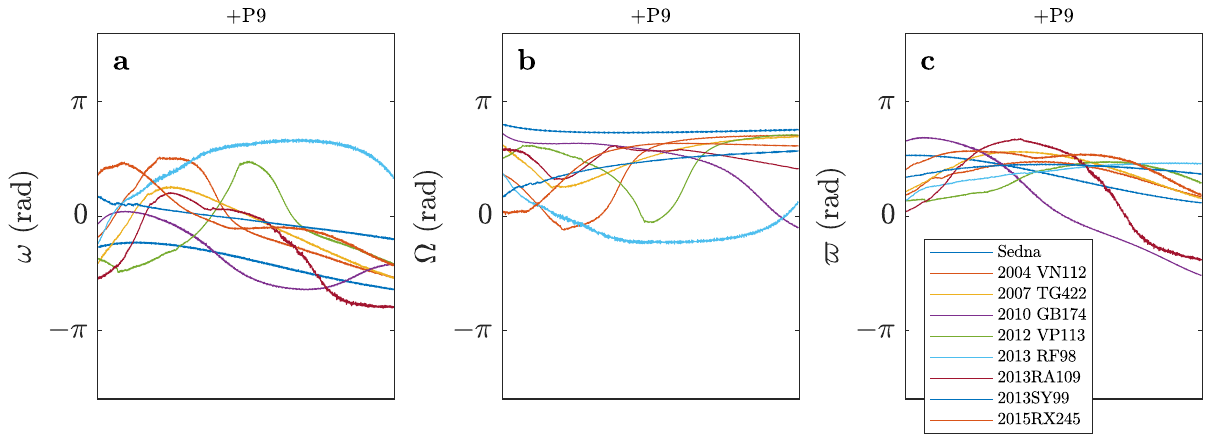}

\vspace*{-13.7cm}
\hspace*{-00cm}
\includegraphics[width=\wdt\textwidth]{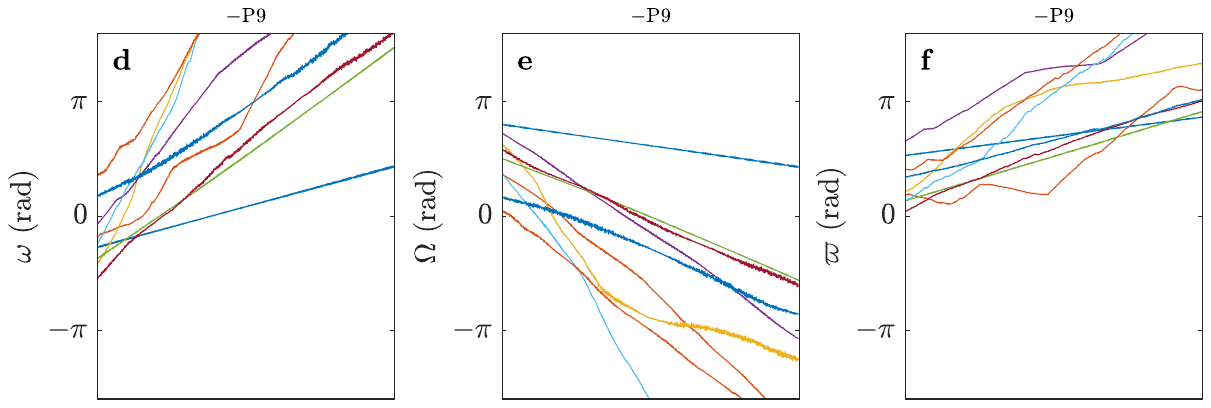}

\vspace*{-14.0cm}
\hspace*{-00cm}
\includegraphics[width=\wdt\textwidth]{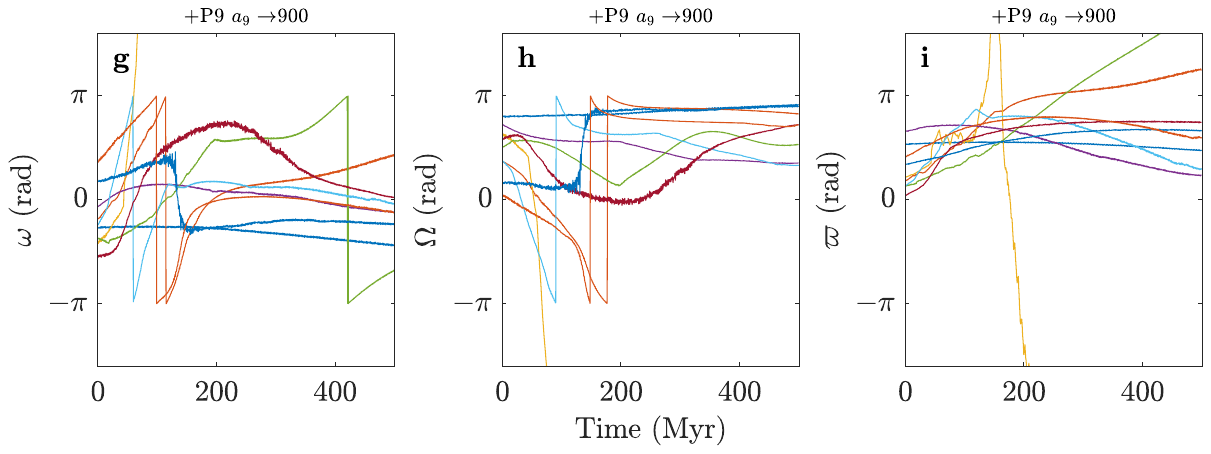}

\vspace*{-06cm}
\caption{
Evolution of \om, \Om, and \vpi\ for several distant
KBOs \citep{fuente16,brownbatygin21}.
(a-c) Integrations including P9 (Orbit A
in \citet{fuente16}, $a_9 = 701$~au) and (d-f) excluding P9.
Angles in (d-f) were ``unwrapped'', i.e., phase jumps removed for 
clarity.
\rev{
(g-i) Including P9 and a stellar CE at the start of the integration, 
which shifts $a_9$ from 701 to $\sim$900~au.
}
\label{fig:KBOsP9}
}
\end{figure}

While P9 does induce confinement in \om, \Om, and \vpi, there 
is significant variation over 500~Myr up to a range of 
$\sim$$1$-$1.3\pi$ (Figs.~\ref{fig:KBOsP9}a-c).
Confinement is absent without P9 and most angles increase/decrease 
monotonically (Figs.~\ref{fig:KBOsP9}d-f). 
\rev{Confinement for the $a_9$ shift to $\sim$900~au is maintained 
uninterrupted for all but one
included KBO regarding \vpi\ (Figs.~\ref{fig:KBOsP9}g-i).}
\rev{Confinement for \om\ and \Om\ is also largely maintained,
except for several phase jumps succeeding the stellar CE/$a_9$ 
shift.}
Note that $\D a_9 > 0$ shifts tend to reduce P9-KBO CEs.
The minimum $\tau$ 
may be estimated by the time interval over which angles drift 
farther apart than the confined range (Figs.~\ref{fig:KBOsP9}a-c), 
yielding several 100~Myr (compare \citet{clement20,batygin24tno}).
Importantly, (i) the minimum $\tau$ refers to complete P9 removal;
for a P9 orbit shift, $\tau$ may be considerably longer, or
de-confinement could be absent entirely, particularly for
$\D a_9 > 0$ (Figs.~\ref{fig:KBOsP9}g-i). (ii) The exact 
details depend on the actual orbits of P9 and KBOs, the former of
which is uncertain. (iii) The critical KBO orbit confinement
concerns \vpi\ \citep{batyginbrown16}, for which $\tau$ is 
substantially longer than
for \om\ and \Om\ (Figs.~\ref{fig:KBOsP9}f and i). Here we just 
require an estimate for $\tau$, which we take as $\sim$\tao~Myr
(similar/shorter than may be inferred from \citet{clement20}).

\section{Discussion \label{sec:disc}}

\begin{figure}[t]
\vspace*{-04.5cm}\hspace*{-02.5cm}
\includegraphics[width=0.8\textwidth]{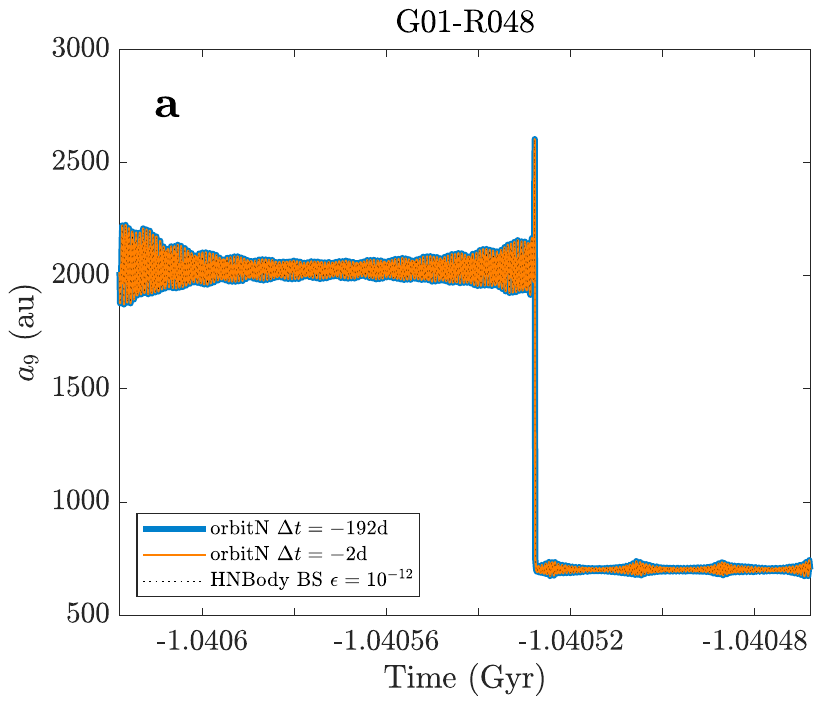}\hspace*{-04.5cm}
\includegraphics[width=0.8\textwidth]{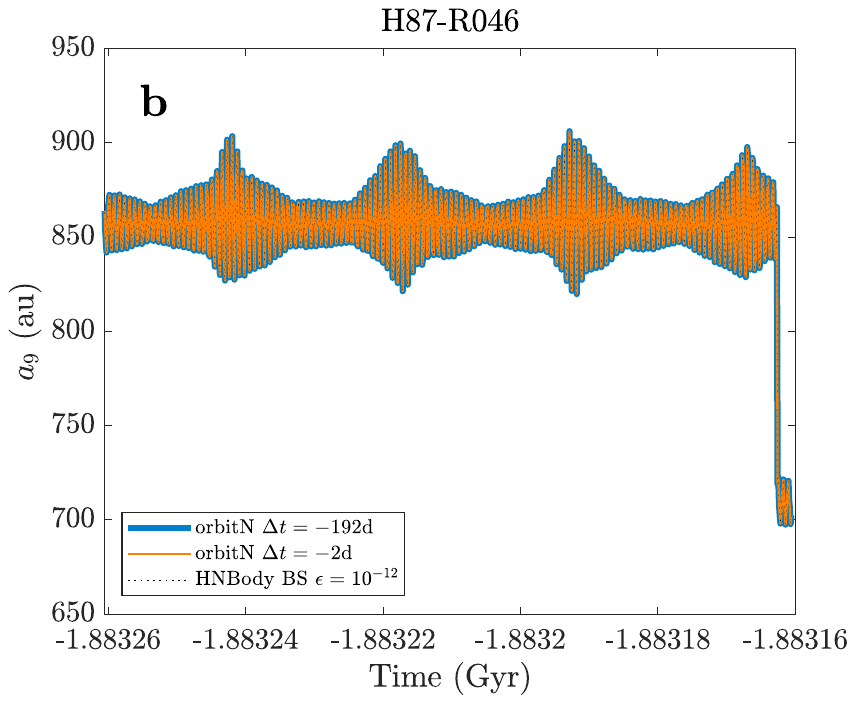}
\vspace*{-04cm}
\caption{
Zoom in on close stellar encounter during (a) run \#48 (G01-R048) and 
rerun using different integration algorithms (\meth).
HNBody BS: Bulirsch-Stoer algorithm as implemented in \hnb\ 
\citep{rauch02} with an accuracy parameter $\epsilon = 10^{-12}$.
The maximum relative difference
in $a_9$ between the three methods across the interval shown
is of order $10^{-5}$. 
\rev{Similar for (b) run \#46 (H87-R046).}
\label{fig:rerun}
}
\end{figure}

Ejections of P9 were not found in our integrations but can not
be ruled out.
Previously estimated probabilities ($P$) for ejecting P9 
over the Sun's age are $\lesssim 3$\%, based 
on general cross sections for interactions between P9 
and passing \rev{field} stars \citep{liadams16}.
Specifically, for $a_9 = 700$~au and $e_9 = 0.6$,
\citet{liadams16} gives $P \simeq 1\%$, which appears
larger than obtained here. The discrepancy could be due
to different methods
and/or different sample sizes, 
and/or limitations of rare event statistics.
Importantly,
we conducted several tests to confirm that our simulations
properly resolve close stellar encounters that disturb P9's
orbit, including
zooming in on strong CEs using different algorithms.
For example, rerun of a strong CE (run \#48, G01-R048,
initial $a_9 = 700$~au) with \orb\ and timestep
$\Delta t = -2$~days (instead of $-192$~days), 
as well as a fundamentally different integration method (Bulirsch-Stoer 
algorithm), yield essentially indistinguishable results
(Fig.~\ref{fig:rerun}, \meth).
\rev{Similar results were obtained for run H87-R046
(Fig.~\ref{fig:rerun}) and G01-R110 (not shown).}

We have recently shown that stellar flybys during the
past 56~Myr are undetectable in Earth's orbital eccentricity, 
as calculated based on astronomical solutions and constrained
by geologic data \citep{zeebehernandez25}.
Even for a flyby in which the 
Sun-like star HD~7977 ($m = 1.07~M_\odot$) would have passed 
within $\sim$3,900~au 2.8~Myr~ago (5\% likelihood, \citet{bailer22}),
we detected no discernible change in Earth's orbital evolution 
over 70~Myr. Notably, such a flyby would cause an immediate 
\rev{but small} shift in P9's orbit (\SI~\ref{app:starhd}).
Thus, possible flybys in the recent past 
may have disrupted P9's orbit (at a distance and $a_9$ of several 
hundred au), but did not necessarily affect the planetary orbits. 
This conclusion is consistent with our result (above) that P9's 
orbit disruption not simply depends on the CE impact strength 
but on the specific stellar trajectory and P9's concurrent 
position in its orbit (\SI~\ref{app:kbelt} \& 
\ref{app:exce}).

Our results imply \rev{additional} obstacles for observational efforts
of locating P9. P9's inferred orbit based on observed
KBO dynamics is not necessarily P9's present orbit. As 
demonstrated here, critical KBO dynamical features persist 
for several 100~Myr, even after P9 removal (consistent with 
\citet{batygin24tno,clement20}). Hence, large shifts 
in P9's orbit following stellar encounters 
during the recent past are undetectable, impeding or 
precluding P9's discovery. At the very least, an effectively 
erratic and abruptly shifting P9 orbit \rev{adds
uncertainties} to P9's proposed on-sky locations,
on which observations have focused (\SI~\ref{app:sky}).
Our results also reconcile contradictory evidence for P9's 
inferred location \citep[e.g.,][]{batyginbrown16,holman16,millholland17,
brownbatygin21,chen25s,siraj25X},
as recent P9 orbit shifts would leave traces at different 
$a_9$ values, possibly ranging from a few 100 to over 1,000~au
(Fig.~\ref{fig:aei9}).

\begin{acknowledgments}
Discussions with David M. Hernandez were helpful and are gratefully 
acknowledged. We also thank the reviewer for useful comments 
that improved the manuscript.
\end{acknowledgments}

\software{\orb\ \citep{zeebe23aj}, \giturl
          }

\appendix
\newcommand{\main}{manuscript}
\renewcommand\baselinestretch{0.7} \small
\renewcommand\thefigure{\thesection.\arabic{figure}}    
\def\vsp{0ex}

\vspace*{-2ex}
\section{Pluto's orbit and integration coordinates \label{app:Pluto}}

Pluto was included in the 4.4-Gyr ensemble integrations, yet 
further consideration showed that our
results do not permit robust conclusions about Pluto's long-term orbital 
evolution. Pluto's orbit is chaotic \citep[e.g.,][]{sussman88}
and it is well known that 
numerical integrations of chaotic orbits sensitively depends
on the physical solar system model chosen (e.g., bodies included, 
general relativity, the Moon, $J_2$, etc.), plus numerical 
parameters such as step size, integration coordinates, etc. Our 4.4-Gyr 
integrations used a default timestep of $-192$~days, which is
sufficient to resolve Pluto's current effective perihelion period
(as well as close encounters between stars and P9, see 
Fig.~\ref{fig:rerun}). However, during a destabilization of Pluto's
orbit, for example, CEs with giant planets may occur, for which
symplectic integrators with large timesteps are particularly unsuitable.
Moreover, we show here that Pluto's orbital evolution prior to 
destabilization (without CEs) depends on the integration coordinates
selected.

\begin{figure}[h]
\centering
\vspace*{-06.0cm}\hspace*{-01cm}
\includegraphics[width=1.0\textwidth]{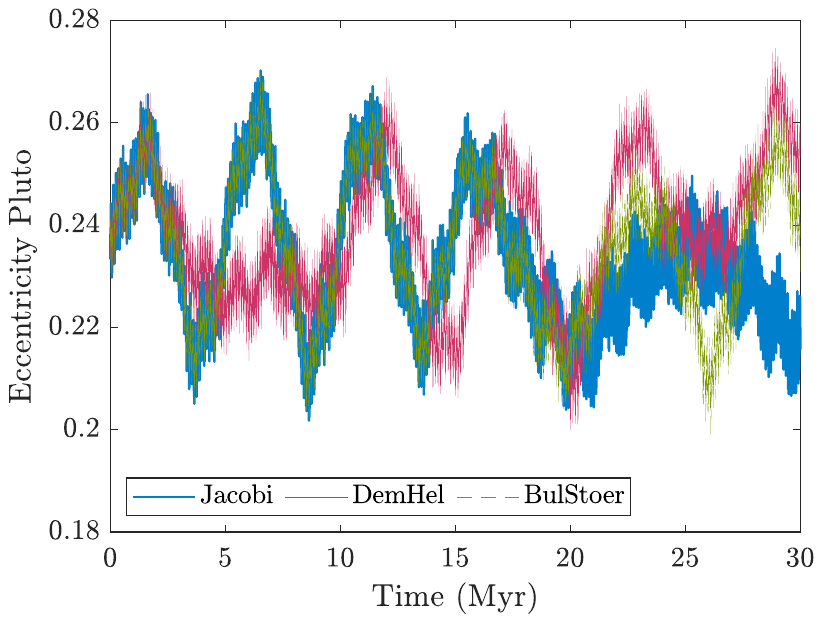} \\
\vspace*{-06cm}
\caption{\scriptsize
\label{fig:Pluto}
Example of Pluto's orbital eccentricity from solar system
integrations
with Jacobi, democratic heliocentric coordinates 
(DemHel), and Bulirsch-Stoer (BS) algorithm. Initial conditions 
at $t = 0$~Myr were taken from run \#33 at $t_0 = -2.407$~Gyr
(see text). Note that Jacobi (blue) and BS (green, most accurate) results are
indistinguishable up to $\sim$20~Myr (blue line is partially 
visible under green line because the latter is dashed).
Democratic heliocentric coordinates yield incorrect results
already after $\sim$3~Myr.
}
\end{figure}

It has been demonstrated that democratic heliocentric (DH)
integration coordinates substantially underestimate Mercury's orbital 
instabilities compared to Jacobi coordinates
\citep{zeebe15apj,rein26dh,hernandez26dh}. Furthermore, \citet{zeebe15apj}
pointed out that symplectic integration of the two-body problem 
in DH coordinates is less accurate than in Jacobi coordinates.
We found a similar result for Pluto's orbit here analyzing, e.g.,
run \#33 at $t_0 = -2.407$~Gyr (H87, $a_{9i} = 700$~au). While Pluto's 
semimajor axis around $t_0$ appeared stable ($\sim$39.5~au), its eccentricity
showed substantial chaotic variations. The system was
re-integrated for 30~Myr using coordinates at $t_0$ as initial
conditions and three different integration methods.
To rule out differences between integrator packages, for the
test we only 
employed the \hnb\ package \citep{rauch02} with (i)
Jacobi and (ii) DH coordinates (both symplectic, 32-day timestep), and 
(iii) the Bulirsch-Stoer (BS) algorithm, accuracy parameter 
$\epsilon = 10^{-12}$. While Jacobi coordinates agreed with the most 
accurate BS results up to $\sim$20~Myr, DH coordinates yielded
incorrect results already after $\sim$3~Myr (Fig.~\ref{fig:Pluto}).
Importantly, our long-term integrations did utilize Jacobi 
coordinates (see \meth). However, our analysis demonstrates that 
drawing any robust conclusions about Pluto's long-term orbital 
evolution requires an in-depth study carefully examining solar 
system models, close encounters, numerical parameters, 
integration methods generally, and integration coordinates specifically.

\vspace*{\vsp}
\section{Stellar flyby effects on Kuiper Belt \label{app:kbelt}}

Stellar flybys affect P9 as well as KBOs. One may ask whether or
not the stellar encounters simulated here would have significant effects
on the general KBO population. To address the issue, we integrated 
1,006 KBOs selected from the JPL Small-Body Database 
\footnote{https://ssd.jpl.nasa.gov/tools/sbdb\_query.html},
including P9, and subjected to CEs with strong effects on P9
as described in the
\main. The KBOs (including distant KBOs) were selected 
as follows. Semimajor axes were chosen in the range 
30~au$ < a <$1,000~au. Furthermore, because many known main KBOs (say, 
30~au$ < a <$100~au) have similar sets of $a$, $e$, and $I$, main 
KBOs were sorted into groups of ten objects with similar orbits.
Each group was represented by one member in the integration to
reduce computing demands. Adding
the distant KBOs with $a$ up to 1,000~au, the procedure yielded 1,006
KBOs total. Next, CEs with strong effects on P9 as described in the \main\ 
were rerun including the 1,006 KBOs to examine the effect of stellar
flybys on the Kuiper Belt.

\begin{figure}[h]
\centering
\vspace*{-08.5cm}
\hspace*{-01cm}
\includegraphics[width=1.2\textwidth]{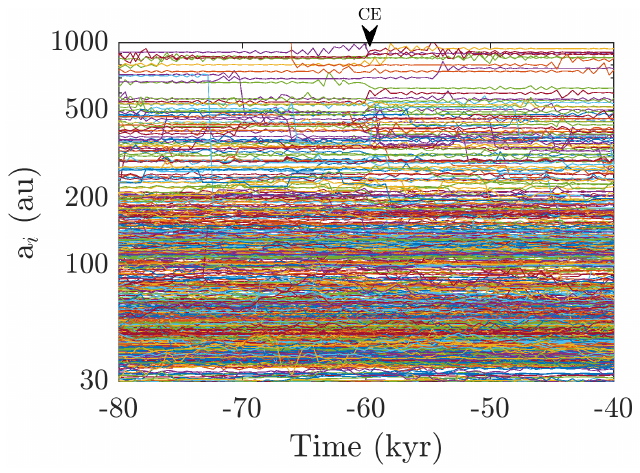}
\vspace*{-08.5cm}
\caption{\scriptsize
Semimajor axis evolution of 1,006 KBOs across a strong close 
encounter with a passing star (arrow marks perihelion passage)
of run \#48 (G01: R048, see Fig.~\ref{fig:rerun} and Table~\ref{tab:CEs}). 
In the rerun, the CE occurs around $t = - 59.7$~kyr
(restarted at $-1.04047$~Gyr of R048).
Note that the critical flyby timescale (say ${\cal O}(\max(a_i)/|v|) 
\simeq 300$~y, where $v$ is the stellar speed) is much shorter 
than the integration time span (tens of kyr).
\label{fig:KBelt}
}
\end{figure}

For example, the CE during run \#48, parameters from \citet{garcia01}
(G01: R048, $a_9$ shift 
$\sim$1,300~au, Fig.~\ref{fig:rerun}, Table~\ref{tab:CEs})
was repeated including KBOs; coordinates at $t = -1.04047$~Gyr 
were used as initial conditions at $t_0$ of the rerun for the outer 
solar system, P9, and the passing star. The Bulirsch-Stoer 
algorithm as implemented in \hnb\ \citep{rauch02} with an 
accuracy parameter $\epsilon = 10^{-12}$ was used; the KBOs
were included as lightweight particles (LWPs) \citep{rauch02}.
For a heavyweight particle integration over 1~Myr, see below.

Note that because of CEs between objects, only slow (not fast, e.g., 
symplectic) integrators can be used for simulating KBO populations. 
Including thousands of KBOs into our main P9 integrations ($4 \times 120$ 
runs over 4.4~Gyr) would require more than 10 million core hours at 
current CPU speeds, which is not feasible.

The results for the KBOs' semimajor axes show minor changes (if any) 
across the CE perihelion passage occurring around $t_0 - 59.7$~kyr 
(arrow, Fig.~\ref{fig:KBelt}).
Only three out of 1,006 KBOs exhibited notable rises or drops
in $a$ (shifts between $\sim$100~au and $\sim$180~au maximum);
none was ejected. An even smaller impact was obtained for the largest 
CE of R049 (G01, Table~\ref{tab:CEs}); only one out of 1,006 KBOs 
showed a notable $a$ shift of $\sim$70~au;
no ejections. For R110 (G01), the impact was slightly larger, 
due to a combination of small $b$ and $v$, and steep \tht\ 
(Table~\ref{tab:CEs}); seven out of 1,006 KBOs showed shifts 
between $\sim$100~au and $\sim$240~au maximum. Nevertheless,
$N = 7$ represent less than 1\% of simulated KBOs and, again, 
there were no ejections. Thus, despite substantial effects
of the stellar CEs on P9's orbit (Fig.~\ref{fig:aei9}), 
our CE integrations 
show no significant disruptions of the main Kuiper belt.

\begin{figure}[h]
\centering
\vspace*{-03.8cm}\hspace*{-07.5cm}
\includegraphics[width=0.7\textwidth]{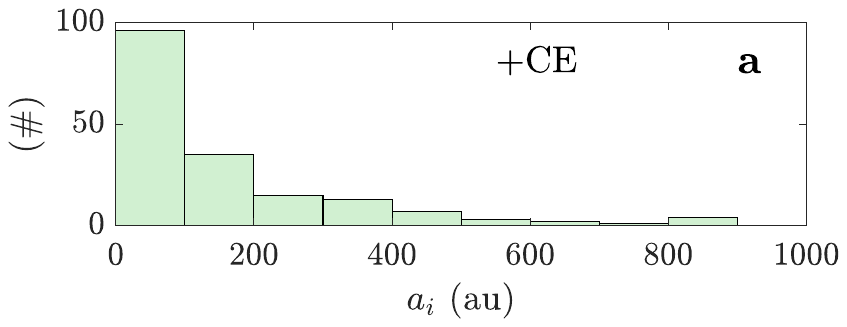} 

\vspace*{-13.8cm}\hspace*{+6.0cm}
\includegraphics[width=0.7\textwidth]{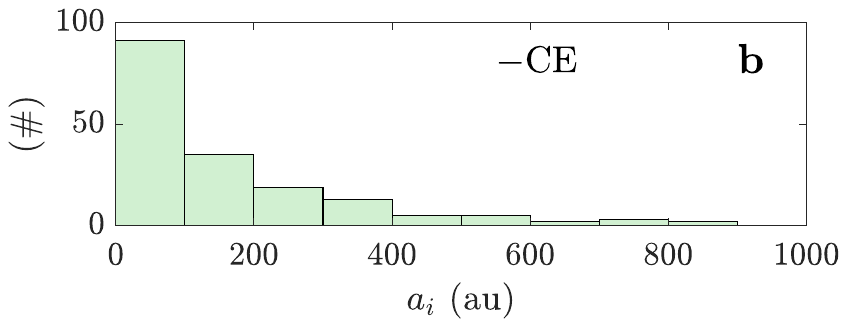}
\vspace*{-07.0cm}
\caption{\scriptsize
Final semimajor axis distribution of 183 KBOs after
1-Myr HWP integration (a) with and (b) without the strongest CE of 
R110 (Table~\ref{tab:CEs}).
\label{fig:KBeltHWP}
}
\end{figure}

We also tested the long-term KBO evolution following the 
R110-CE, selecting 183 KBOs with 30~au$ < a <$1,000~au in a 
heavyweight particle (HWP) \citep{rauch02} integration over 1~Myr. 
For comparison, we also performed the integration without the 
stellar CE. The difference in the final semimajor axis distribution
is minor (Fig.~\ref{fig:KBeltHWP}).

The results underline again that
predicting the impact of stellar encounters on solar
system objects requires considering various factors, not just
the minimum passing distance (impact parameter $b$).
Other critical factors include stellar mass and speed, 
i.e., impulse (including $b$, see Table~\ref{tab:CEs}). 
Next, the specific stellar 
trajectory and the object's concurrent position in its 
orbit are key. For instance, the minimum distance between 
the star and, say, P9 may be smaller than $b$ (Table~\ref{tab:CEs}). 
Also, $b$ in relation to the object's semimajor axis ($a$)
matters. Usually, for $b \gg a$, the impact is stronger, the 
larger $a$.

\begin{figure}[h]
\centering
\vspace*{-03.5cm}\hspace*{-01cm}
\includegraphics[width=0.6\textwidth]{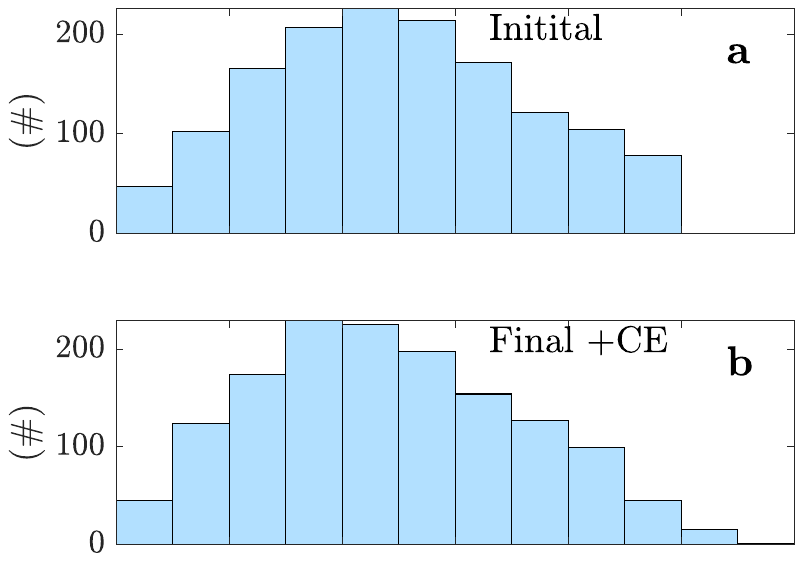} \\
\vspace*{-07.3cm}\hspace*{-0.9cm}
\includegraphics[width=0.6\textwidth]{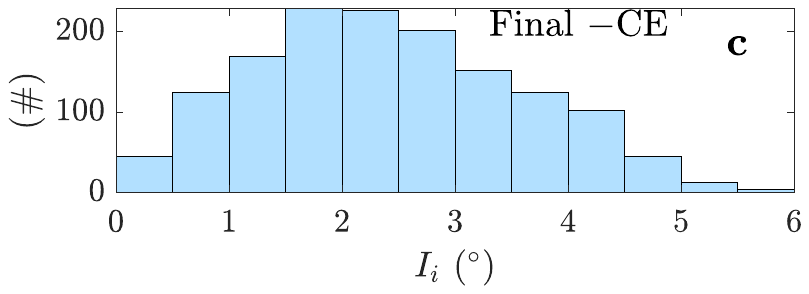}
\vspace*{-06cm}
\caption{\scriptsize
Stellar CE and
inclination distribution of the cold classical Kuiper Belt.
(a) Initial distribution. Final distribution after 100~kyr
rerun (b) with and (c) without the strongest CE of R110 
(Table~\ref{tab:CEs}).
\label{fig:coldKB}
}
\end{figure}

In addition to the potential CE effects on the main Kuiper Belt,
one may wonder whether stellar flybys would disturb the 
free inclination distribution of the cold classical Kuiper Belt 
(CCKB), which has been suggested to be largely of primordial nature 
\citep{batygin20}. We selected 1,430 objects 
\footnote{https://ssd.jpl.nasa.gov/tools/sbdb\_query.html}
with $42 < a_i < 48$~au and $I_i < 5\deg$
and included the objects in a rerun across the strongest 
CE of R110 (Table~\ref{tab:CEs}). Again, the Bulirsch-Stoer 
algorithm was used and the KBOs included as LWPs.
The time span covered 100~kyr,
$\sim$30~kyr prior to, and $\sim$70~kyr after, the CE.
For comparison, we also performed the integration without the
stellar CE.

Importantly, the CCKB inclination distribution changes across
the integration, regardless of the CE (Fig.~\ref{fig:coldKB}).
Thus, the critical result is that the final distributions with and 
without CE are nearly
indistinguishable, suggesting that the stellar CEs as studied 
here also have a minor effect on the CCKB inclination distribution.
Note that because of the minor effect, we omit a decomposition 
into free and forced elements \citep{batygin20}.

\vspace*{\vsp}
\section{Star HD~7977 \label{app:starhd}}
We also evaluated the potential
effect of star HD~7977 on P9's orbit (initial $a_9 = 700$~au), 
in case HD~7977 ($m = 1.07~M_\odot$, $v = 26.8$~km~s$^{-1}$, 
\citet{bailer22}) would have passed within $\sim$3,900~au 
(impact parameter $b$) 2.8~Myr~ago (5\% likelihood, \citet{bailer22}).
Note that the flyby timescale (say ${\cal O}(a_9/|v|) \simeq 120$~y)
is much shorter than P9's orbital period ($2\pi \sqrt{a_9^3/GM} 
\simeq 18,500$~y). 

HD~7977's ICRS equatorial coordinates were obtained from 
Gaia DR3 and transformed to heliocentric ecliptic coordinates 
(\v{x}, \v{v}) using \apy
\footnote{gea.esac.esa.int/archive;  www.astropy.org}.
HD~7977's trajectory was initiated at 1~pc distance with
Gaia's $\v{v}_0$, while $\v{x}_0$ was adjusted to match
$b \simeq 3,900$~au \citep{bailer22}. Note that all parameters
have uncertainties, P9's orbit is unknown, and hence so is P9's
possible position in its orbit during HD~7977's perihelion passage.
Thus, we varied P9's mean anomaly (in 12 steps of 30\deg)
to simulate different approaches between HD~7977 and P9.
The results indicate that
such flybys would have caused shifts in P9's orbit across the 
CE in $a_9$, $e_9$, and $I_9$ by a few au, $\lesssim 0.02$, 
and $\lesssim 0.2$\deg, respectively.

\vspace*{\vsp}
\section{Examples of close stellar encounters \label{app:exce}}

We first evaluate the frequency of stellar CEs, i.e., we 
estimate the encounter rate \Gam\ at which stars enter 
a sphere of radius $r$ around the Sun, which may be approximated as:
\begin{equation}
\Gam \simeq \textstyle
        \sqrt{\frac{8}{\pi}} \ C \ \pi r^2 \sum_i n_i \sig_i \ ,
\label{eqn:gam}
\end{equation}
where $C$ is a factor accounting for model incompleteness (see 
below), $n_i$ is the number density per pc$^{-3}$ of stars of 
type $i$ and $\sig_i^2$ the variance of its velocity ($\boldsymbol{v}$)
distribution, i.e., $\sig_i = $ dispersion (see e.g., Table~1 
in \citet{heisler87}). 
Importantly, Eq.~(\ref{eqn:gam}) is only valid for large $r$ and $v$,
ignores gravitational focusing, etc.
Also note that Eq.~(\ref{eqn:gam}) uses
\sig\ (not speed); the mean speed of a Maxwell-Boltzmann
distribution is $\sqrt{8/\pi} \cdot \sig$. When using
speed/velocity, the factor $\sqrt{8/\pi}$ 
may be replaced by unity \citep{liadams16,garcia01}.
The standard model of \citet{heisler87} gives a mean encounter 
rate \Gam\ within $r = 1$~pc of $\sim$13~Myr$^{-1}$. However, 
accounting for incompleteness by sampling from a self-consistent 
Galaxy model \citep{bailer18}, gives $\sim$20~Myr$^{-1}$ (\meth),
which yields $C = 1.54$. Using Eq.~(\ref{eqn:gam})
with $C = 1.54$ and, say $r = 1000$~au, 
$\Gam \simeq 0.5$~Gyr$^{-1}$.
Thus, over \tao~Myr ($\tau$) one may roughly estimate a $\sim$25\% chance
of a stellar flyby within 1000~au. Note that this is an estimate 
($r$ is small, not large) and is independent of stellar mass, velocity, 
particular trajectory, etc. Next, we discuss specific examples of our 
numerical results.

\begin{table}[h]
\centering
\caption{Parameters of selected close encounters (initial
$a_9 = 700$~au). \label{tab:CEs}}
\begin{tabular}{@{}lcrrrrrrrrrr@{}}
\toprule
Run & SP &  $m$  & $d_9$& $b$  & $v$  & $J$   & \tht    
                               & $\D a_9$ & $\D e_9$ & $\D I_9$ & $\D \vpi_9$ \\
    &    &(\Msun)& (au) & (au) &(km/s)&(m/s)  & ($\deg$)& (au) & & (\deg) & (\deg) \\
\toprule
006 & H87 & 0.47 &  873 &  740 & 18.2 &  62.6 & $ 39.8$ & $+37$ & $-0.04$ & $-0.1$ & $+5.3$ \\
046 & H87 & 0.65 &  106 &  589 & 96.1 &  20.4 & $-57.1$ & $+148$ & $-0.05$ & $-0.1$ & $+18.4$ \\
048 & H87 & 0.11 &   98 &  500 & 15.0 &  27.2 & $ 29.3$ & $+74$ & $-0.01$ & $-0.3$ & $+7.7$ \\
048 & G01 & 0.26 &   63 &  498 & 14.6 &  63.4 & $ 34.6$ & $+1343$ & $+0.07$ & $-6.0$ & $+274.6$ \\
049 & G01 & 0.63 &  137 & 1016 & 27.4 &  39.8 & $ 36.9$ & $+194$ & $-0.22$ & $+2.6$ & $+32.9$ \\
110 & G01 & 0.46 &  575 &  317 & 20.1 & 127.9 & $ 74.0$ & $+181$ & $+0.04$ & $-1.7$ & $+7.4$ \\
\botrule
\end{tabular}
\tablecomments{\footnotesize
SP = Stellar Parameters from H87 \citep{heisler87},
G01 \citep{garcia01} (\meth).
$m, v$ = stellar mass and speed, $d_9$ = min. distance
star-P9, $b$ = impact parameter, impulse $J = 2Gm/(vb)$, 
$\tht = \arcsin (v_z/v)_0$ is the angle between the initial
stellar velocity vector and the ecliptic.}
\end{table}

Stellar encounters that cause significant P9 orbit shifts in
our simulations
were primarily due to close approaches, rather than large stellar 
masses, say $m \gg \Msun$. That is, due to CEs with small impact 
parameter ($b$) between star and Sun and/or small minimum distance 
between star and P9 ($d_9$, see Table~\ref{tab:CEs} for examples).
For illustration, we selected CEs with a range of parameters,
including one CE with large impulse ($J$, see Table~\ref{tab:CEs},
R110), using parameters from \citet{garcia01}.
{\it Importantly, the strong CE was included to
examine maximum potential impacts on the Kuiper belt 
(\SI~\ref{app:kbelt}); the strong CE is less likely 
to occur over shorter time intervals.}

In many cases the minimum distance star-P9 ($d_9$) 
is smaller than $b$, again emphasizing that P9's orbit disruption
not simply depends on the CE's overall impact strength but on the 
specific stellar trajectory and P9's concurrent position in its orbit 
(see, e.g., H87: R046, R048; G01: R048, R049). In addition, R046
shows a relatively modest impulse (larger $b$ and $v$), yet P9's orbit
is significantly affected as $d_9$ is only $\sim$$\frac{1}{5}b$.
Stellar trajectories with a steep angle \tht\ (e.g., R110) 
tend to shift inclinations of P9's and KBO orbits 
(\SI~\ref{app:kbelt}).

\vspace*{\vsp}
\section{Stellar mass functions \label{app:mfunc}}

As mentioned in Section~\ref{sec:flybys}, the G01 and H87 stellar 
mass functions
do not include stellar masses $m<$0.21 and $m<$0.11~\Msun, 
respectively. Thus, we also tested \citet{reid02}'s (R02's)
parameterization for main-sequence stars and included 
$m \geq 0.08$~\Msun. From R02, we use:

\begin{equation}
\frac{dn}{dm} = \beta m^{-\alpha} \ , \\[2ex]
\end{equation}
with $\alpha = 1.3, 2.8$, and 4.8 for $m < 0.7$, 
$0.7 < m < 1.1$, and $m > 1.1$, where $m$ is in solar
masses and $\beta$ is set to yield equal values at mass 
interval edges.
R02's $n$'s were normalized to H87's total mass density 
of $\rho_{\odot} = 0.036$~\Msun~pc$^{-3}$ \citep{heisler87}, 
which refers to main-sequence stars.

\begin{figure}[h]
\centering
\vspace*{-05.0cm}\hspace*{-01cm}
\includegraphics[width=0.9\textwidth]{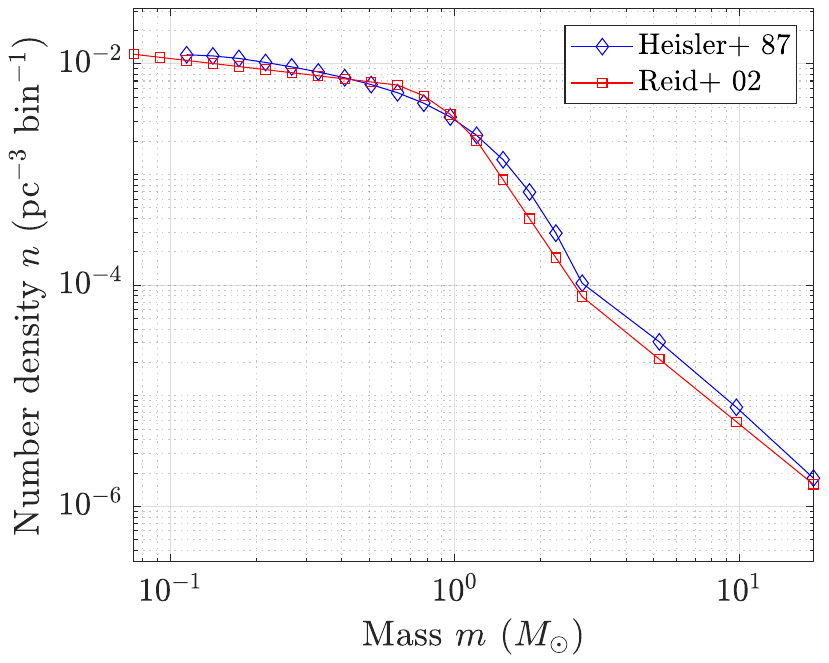} \\
\vspace*{-05cm}
\caption{\scriptsize
\citet{heisler87}'s (H87's) and \citet{reid02}'s (R02's) stellar 
mass functions evaluated at H87's bin steps and normalized to 
0.036~\Msun~pc$^{-3}$ total mass density for main-sequence stars
\citep{heisler87}. 
The break in slope at $m \simeq 2.8$~\Msun\ is due to
a change in H87's bin size.
Note additional mass bins $m < 0.11$~\Msun\ for R02 and
slightly larger values between $m = 0.45$ and 1~\Msun.
\label{fig:mfunc}
}
\end{figure}

H87's and R02's mass functions are similar, only the latter is 
smaller at most masses (Fig.~\ref{fig:mfunc}) because at a given 
$\rho_{\odot}$, adding mass bins (here $m < 0.11$~\Msun),
reduces $n$ at other masses. 
However, one notable exception is the mass range 0.45 to 1~\Msun, 
where R02's function is slightly larger. This mass range is important 
for impactful CEs (\SI~\ref{app:exce}) and, as a result,
the impact of H87's and R02's mass functions on P9 orbit shifts
is similar (Fig.~\ref{fig:aei9}).

\vspace*{\vsp}
\section{Stellar injections/removal: Coordinates \& energy \label{app:injerg}}
\rev{
At the prescribed $\Gam$ and \rmx\ (see above), a single passing 
star was integrated at a given time, appropriately included as
the final body (largest heliocentric distance, here $n = 7$)  
in Jacobi integration coordinates ($\v{X}^J_s$), suitable for 
hierarchical systems \citep{wisdom91}. Random stellar injection 
coordinates, however, were derived in heliocentric coordinates
($\v{X}^H_s$). Theoretically, coordinate 
transformations would hence be required at each stellar 
injection/removal of previous star, 
including transformations due to GR and symplectic corrector, 
as well as between Jacobi, barycentric, and heliocentric frames.
Notably, changes in stellar $\v{X}^J_s$ and mass only affect the final,
stellar Jacobi coordinates, not the planetary Jacobi coordinates
($n < 7$); $\v{X}^J_s$ is the stellar position relative to the solar 
system's barycenter (here of Sun + planets). The difference 
$\delta_{JH} = | \v{X}^J_s - \v{X}^H_s |$ is $\sim$$m_9 a_9(1 + e_9)/M_\odot
\simeq 0.034$~au at maximum, or a relative difference of $1.6\e{-7}$ with 
respect to $\rmx = 1$~pc. Given the randomly drawn stellar 
injection coordinates and the non-systematic $\delta_{JH}$
due to non-systematic injection times (see above), 
$\v{\delta}_{JH}$ may be ignored for simplicity.
}

\begin{figure}[b]
\def\wdt{0.8}
\centering
\vspace*{-4.0cm}\hspace*{-4.5cm}
\includegraphics[width=\wdt\textwidth]{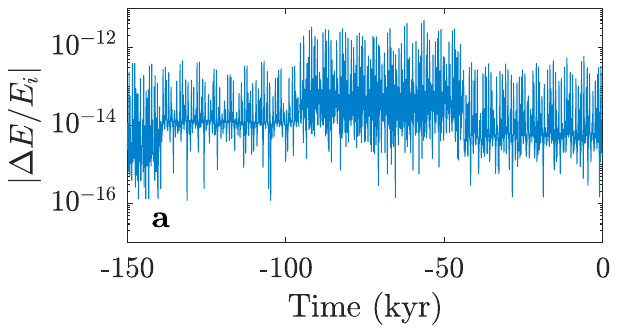 }\vspace*{-3.0cm}\hspace*{-6.2cm}
\includegraphics[width=\wdt\textwidth]{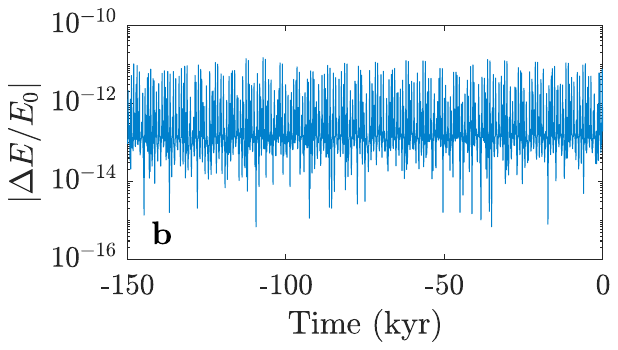}\vspace*{-3.0cm}\hspace*{-6.2cm}
\includegraphics[width=\wdt\textwidth]{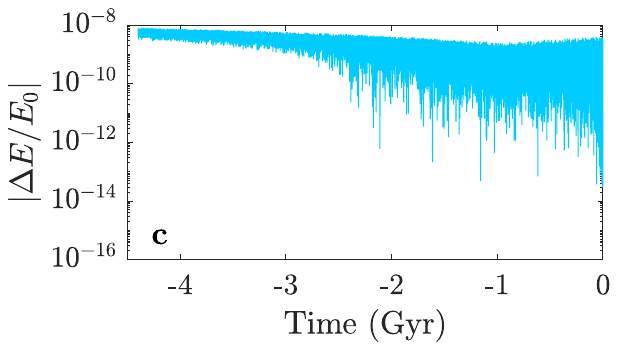}
\vspace*{-02cm}
\caption{\scriptsize
Examples of changes in relative energy for different integrations. 
(a) First $\sim$3 flyby sequences (from R001) with stellar injection/removal
at $t_i$'s (steps); $|\D E/E_i| = |(E(t) -E(t_i))/E(t_i)|$, with $E(t_i)$ 
reset at each $t_i$.
(b) Rerun of R048 across a strong stellar CE and $a_9$
shift (see Fig.~\ref{fig:rerun}). 
All bodies and $E_0$ were re-initiated at $t = 0$.
(c) Outer solar system integration without flybys over 4.4~Gyr using 
the standard timestep $\Delta t = -192$~days.
Note that $E_0$ may be orders of magnitude smaller excluding
(vs.\ including) a field star. Thus, even at similar $\D E$, $|\D E/E_0|$ is 
substantially larger.
\label{fig:erg}
}
\end{figure}

\rev{
Given the change in stellar position, velocity, and mass across injection/removal, 
the system's total long-term energy relative to $E(t = 0)$ is not conserved,
only piecewise for the duration of a single flyby (Fig.~\ref{fig:erg}a).
In addition, we tested energy changes across
a strong stellar CE  (Fig.~\ref{fig:erg}b) and
the long-term energy conservation of our integrations for the outer solar 
system without flybys over 4.4~Gyr using the standard timestep
$\Delta t = -192$~days (Fig.~\ref{fig:erg}c). The tests indicate 
proper long-term energy conservation (as expected for symplectic integrators),
as well as across strong stellar CEs and $a_9$ shifts (Fig.~\ref{fig:erg}b).
}

\vspace*{\vsp}
\section{P9 orbit shifts: Probability estimates \label{app:est}}

Following a sufficiently strong stellar CE, P9's orbit shifts 
in space. Importantly, generally {\it all} \ P9 orbital elements 
change, hence there is no unique metric quantifying the magnitude
and frequency of P9 orbit shifts over time. The metric used below 
and the probability estimates derived from it are therefore somewhat 
arbitrary. For example, given the significance of $\vpi_9$ for 
KBO clustering, one could focus on $\D \vpi_9$.
Alternatively, one could select the short-term shift in 
P9's position ($\D \boldsymbol{r}_9$) centered on the stellar 
perihelion passage. However, $\D \boldsymbol{r}_9$ is unsuitable 
for quantifying P9's long-term orbital changes, which is critical
for the present study. Crucially, note that while statistics 
provide clues about likelihood, the probabilities do not reveal 
whether an event occurred or not.

\begin{table}[h]
\vspace*{-1ex}
\caption{P9 orbit shifts for four sets of integrations 
($N = 119$ each). \label{tab:shift}}
\begin{tabular}{@{}lrrrrr@{}}
\toprule
Set     & $n_{\rm CE}$          & $f$(4.4~Gyr)          & $\bfc$ (0.5~Gyr)$^a$
        & \sfc(0.5~Gyr)$^b$ \\
        & \del$> a_{9i} \x 0.1$ & \del$> a_{9i} \x 0.1$ & \del$> a_{9i} \x 0.1$ 
        & \del$> a_{9i} \x 0.1$\\
\toprule
G01-500 &   44                  &      37\%             &  4.2\%  & 3.4\% \\
G01-700 &   89                  &      75\%             &  8.5\%  & 5.9\% \\
H87-700 &   58                  &      49\%             &  5.5\%  & 5.9\% \\
R02-700 &   62                  &      52\%             &  5.9\%  & 5.9\% \\
\botrule
\end{tabular}
\tablecomments{\footnotesize
$n_{\rm CE}$ = number of CEs. $f$ = fraction in \% (see below).
Notation for the integration set refers to stellar parameter (G01, H87, R02,
\citet{garcia01,heisler87,reid02}) and initial $a_{9i} = 500$ and 700~au
(Fig.~\ref{fig:aei9}).
\rev{
Note that the G01 option uses a stellar mass function that tends to 
yield somewhat larger stellar masses 
\cite[see Fig.~2 in][]{zeebehernandez25}.
$^a$Average 4.4-Gyr fraction scaled to $\tau = 0.5$~Gyr.
$^b$Fraction counting \nCE\ from integrations only across 
the interval [$-$0.5 0]~Gyr. $\bfc$ and $\sfc$ differ mostly due to 
runs including multiple \nCE\ per run with both $\D a_9 > 0$ 
and $<0$. Given that the actual $a_9$ is unknown, \sfc\
may be an underestimate.
}
}
\end{table} 

Here we focus on
$\D a_9$, $\D e_9$, and $\D I_9$ (Fig.~\ref{fig:aei9}), which, 
again, generally all change upon stellar CEs. For convenience,
we combine the equivalent contributions of the
three shifts ($\del_i$) into a single variable (\del), measured
in units of distance. For $a_9$-shifts, $\del_a = \D a_9$.
Given that aphelion/perihelion distance equals $a_9(1 \pm e_9)$,
for eccentricity shifts, we take $\del_e = a_9 \D e_9$ as an 
equivalent distance shift. For inclination shifts, we take
the arc $\del_I = a_9 \D I_9 \frac{2\pi}{360}$. Finally, 
$\del = \textstyle \sum_i |\del_i|$, which is evaluated across 
the CE.

For the four sets of integrations (Fig.~\ref{fig:aei9}), we 
calculate the number of CEs ($n_{\rm CE}$) with \del$>$10\%
of initial $a_9$ for $N = 119$ proper runs (excluding R107, see
\meth) over 4.4~Gyr (Table~\ref{tab:shift}). 
\rev{
For instance,
applying the above \del-metric to the simulations, one may estimate a 
37-75\% chance for CEs with \del$> a_{9i} \x 0.1$ to 
occur across 4.4~Gyr.} One could further extrapolate these numbers 
to the recent past using $\tau$. Importantly though,
$\tau$ has uncertainties; based on \citet{clement20},
$\tau$ appears $>0.5$~Gyr. 
\rev{
If we use $\tau = \tao$~Myr (\res),
the corresponding chances would be about 4-9\% using \bfc,
and 3-6\% using \sfc\ (see caption Table~\ref{tab:shift}).
} 
However, our 
$\tau$ estimates refer to complete P9 removal and would
generally be longer for P9 orbit shifts and when considering
\vpi\ alone (Fig.~\ref{fig:KBOsP9}). 
Finally, as pointed out above, the probabilities
provided here only apply to the specific metric selected.

\vspace*{\vsp}
\section{P9 location shifts \label{app:sky}}

\begin{figure}[t]
\def\wdt{0.75}
\centering
\vspace*{-04cm}\hspace*{-04cm}
\includegraphics[width=\wdt\textwidth]{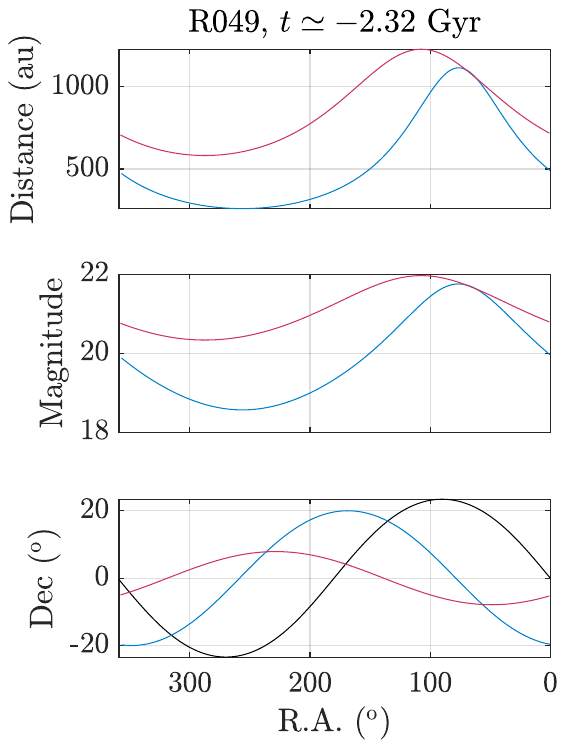}\hspace*{-06cm}
\includegraphics[width=\wdt\textwidth]{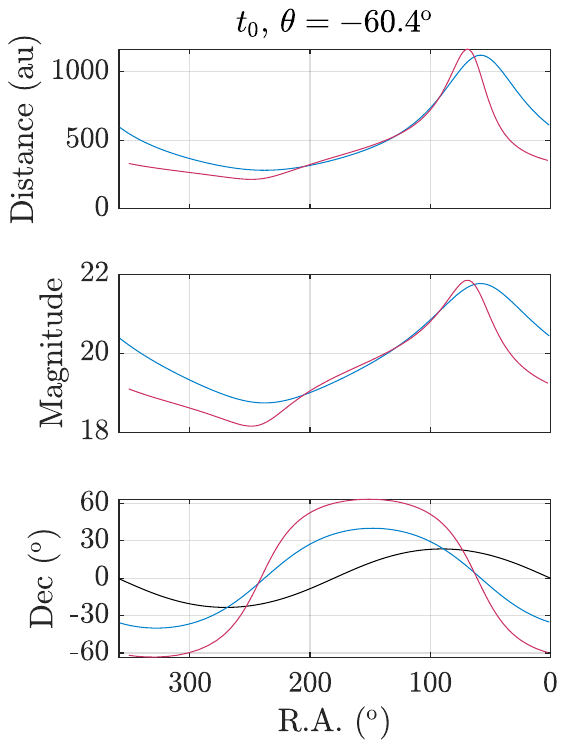}\hspace*{-06cm}
\includegraphics[width=\wdt\textwidth]{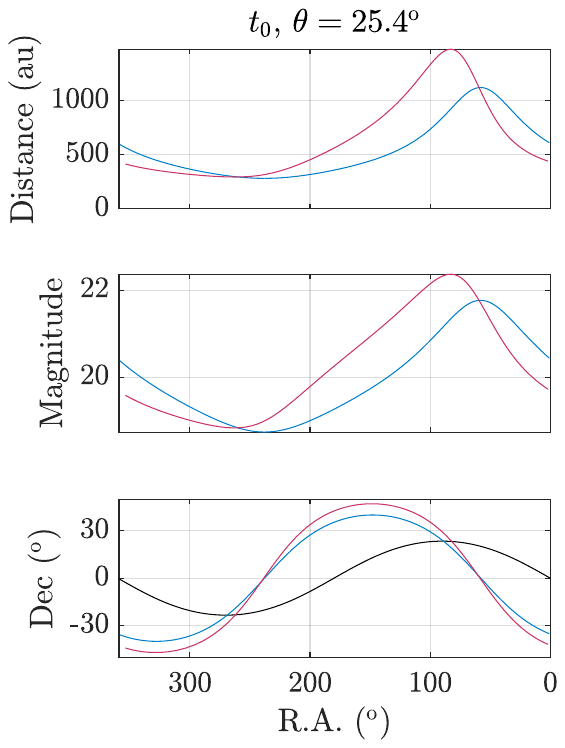}\vspace*{-04cm}
\caption{\scriptsize
Examples of P9 location shifts from pre-CE (blue) to post-CE (red);
black line (bottom panels) indicates the ecliptic plane.
Left column: R049 CE at $t \simeq -2.32$~Gyr (see Table~\ref{tab:CEs}).
Center column: Starting at P9's present assumed orbit 
($a_9 = 701$~au) and including a CE with $m = 0.45$~\Msun,
$b = 1201$~au, and $\tht = -60.4\deg$.
$\tht = \arcsin (v_z/v)_0$ is the angle between the initial
stellar velocity vector and the ecliptic (Table~\ref{tab:CEs}).
Note that while the CE's impact on $a_9$ is minor, the impact
on P9's OSL is substantial.
Right column: Same as center, except $b = 1211$~au and 
$\tht = 25.4\deg$.
\label{fig:skyloc}
}
\end{figure}

\rev{
Our 4.4-Gyr integrations provide examples of possible P9 orbital 
shifts in $a$, $e$, and $I$. However, changes in orbital geometry 
that relate to present on-sky locations (OSLs) are more difficult to 
assess because present and past OSLs from our integrations 
may differ substantially. First, P9's orbit exhibits secular changes
over time (albeit slow) and second, single or multiple CEs over Gyr-time
scale (even if small to modest) change P9's orbital geometry.
For example, P9's OSL prior to a large CE at $t \simeq -2.32$~Gyr 
of run R049 already differs from P9's assumed present OSL 
(Fig.~\ref{fig:skyloc}, left panels, blue lines). P9's post-CE
orbit (red lines) represents a major OSL change but may not be 
applicable to the present (or recent past) because of different 
pre-CE conditions. As a first step toward exploring possible 
flyby effects on P9's present/recent OSL, we ran 
additional simulations starting at P9's present assumed orbit
and included stellar encounters with different
geometries. The results are sensitive to various parameters,
including the angle \tht\ (see Table~\ref{tab:CEs}) between the 
initial stellar velocity vector and the ecliptic 
(Fig.~\ref{fig:skyloc}, middle and right panels).
Properly probing the parameter space of different flyby geometries
relative to possible P9 orbital configurations and parameters 
including stellar mass, velocity, \tht, etc.\ and their 
effect on OSLs requires a separate
suite of simulations and should be explored in future work.
}

\bibliographystyle{aasjournalv7.1}
\bibliography{ms-arxiv.bbl}

\end{document}